\documentclass[fleqn,10pt]{wlscirep}
\usepackage[utf8]{inputenc}
\usepackage[T1]{fontenc}
\usepackage{booktabs}
\usepackage{array}
\usepackage{graphicx}
\usepackage{placeins}
\usepackage{needspace}
\usepackage{longtable}
\usepackage{url}

\title{Recognizing Male Chimpanzees from Wild Pant-hoot Calls using Artificial Intelligence}

\author[1,2,*]{Yusuf Brima}
\author[2]{Lara M. Southern}
\author[1]{Ulf Krumnack}
\author[1]{Gunther Heidemann}
\author[2]{Simone Pika}
\affil[1]{Computer Vision, Institute of Cognitive Science, Osnabr\"uck University, Osnabr\"uck, Germany}
\affil[2]{Comparative BioCognition, Institute of Cognitive Science, Osnabr\"uck University, Osnabr\"uck, Germany}
\affil[*]{ybrima@uos.de}


\begin{abstract}
Individual recognition is a vital component of social cognition in group-living species, particularly in chimpanzees (\textit{Pan troglodytes}), which live in dynamic fission--fusion societies. Recent advances in machine learning, and deep learning in particular, have shown that individual identity can be learned from vocalizations across a range of species, including from long-distance chimpanzee pant-hoots. We asked how reliably classifiers could identify known males from travel pant-hoots and which acoustic differences between callers recurred across dates. We analyzed 501 pant-hoot clips from 11 field-identified adult males recorded on 85 dates in Loango National Park, Gabon. On held-out dates, a support vector machine using pretrained Perch 2.0 features achieved 61.7\% macro-F1, compared with 40.4\% for mel-frequency cepstral coefficients. Perch achieved 60.7\% macro-F1 when entire months and a seven-day buffer on either side were excluded from training. We adjusted 29 acoustic measurements for recording date, clip duration, sound level, and the spectrum of quiet frames. Caller differences in spectral shape, median pitch, and peak timing persisted in within-date permutation tests corrected for multiple comparisons. For males recorded on the same day, we used other dates to predict which member of each pair would have the higher value. With dates weighted equally, agreement reached 74.7\% for spectral entropy and 69.4\% for the proportion of energy between 250 and 500~Hz. Agreement for peak spacing varied with the detection settings. The distribution of energy across frequencies distinguished callers across dates, although recording distance and background sound may have contributed. Playback experiments that vary low-frequency energy while preserving call timing could test whether chimpanzees use this cue to recognize familiar males.
\end{abstract}

\begin{document}
\flushbottom
\maketitle

\section*{Introduction}

Individual recognition is a pivotal component of social cognition, allowing animals to form, maintain, and update relationships across time and context \cite{yorzinski2017cognitive,tibbetts2007individual}. Recognizing a particular social partner allows an animal to draw on previous encounters when choosing whom to approach, avoid, or join in an alliance. This capacity is especially important in fission--fusion societies, where individuals regularly separate into temporary parties and reunite with partners they may not have encountered for some time \cite{lehmann2007fission}.

Vocalizations provide one means of recognizing a social partner who is out of sight. In bottlenose dolphins (\textit{Tursiops truncatus}), for example, the frequency contour of a learned signature whistle conveys the identity of its owner \cite{janik2006signature}. For a call type shared by members of a group, identity cues may also lie in how each individual produces the call. A caller may differ from others in pitch, in the distribution of energy across frequencies, or in the timing of successive elements. Such differences offer a listener a potential cue to identity if they recur across encounters.

Wild chimpanzees (\textit{Pan troglodytes}) communicate through facial expressions, gestures, and vocalizations~\cite{goodall1986gombe}. When community members travel in separate parties, their long-distance pant-hoots can reach social partners they cannot see. Adult males produce pant-hoots more frequently than adult females~\cite{kalan2019dimorphism}. In the Rekambo community, males with stronger social bonds responded more quickly to one another during inquiring pant-hoot exchanges \cite{southern2025}. Which properties of a pant-hoot could allow a listener to recognize a familiar male under these circumstances?

A pant-hoot can comprise an introduction, build-up, climax, and let-down, each with a distinct acoustic structure \cite{goodall1986gombe,fedurek2016}. Early acoustic studies documented individual differences in pant-hoot structure \cite{marler1975,mitani1996}, and Fedurek et al.\ showed that information about identity, age, rank, and behavioral context varied across call phases \cite{fedurek2016}. Although differences have also been reported between neighboring communities \cite{crockford2004}, Desai et al.\ found more consistent individual than community differences in their sample \cite{desai2022}. Studying travel pant-hoots from a single community therefore allows us to ask which spectral and temporal differences distinguish males engaged in a similar activity context, and whether those differences recur on separate recording dates.

Audio representations learned from bird sounds have transferred to other bioacoustic tasks \cite{ghani2023}, and pretrained models have been applied to caller identification in northern gray gibbons and white-faced capuchins \cite{cauzinillegibbon2024,vega2025}. In chimpanzees, Leroux et al.\ used a model trained on human voices to distinguish three individuals across several types of vocal element \cite{leroux2021}. Their evaluation used randomly partitioned elements. With such a split, training and test clips may share background sounds from the same bout or recording day, which can influence identification \cite{stowell2019individual,arnaud2023}. Holding out entire dates tests whether a classifier can identify the same males on another day.

Identifying the caller still leaves open which features distinguish his calls. For example, if one male's pant-hoots tend to concentrate more energy at certain frequencies, recordings from other dates should help predict which male has the greater proportion on a day when both are recorded. A difference that recurs in this way may provide a candidate cue for playback experiments, although recording distance and background sound may also contribute to it.

In this work, we examined 501 travel pant-hoot clips from 11 field-identified adult males recorded on 85 dates in Loango National Park, Gabon. We compared pretrained representations with conventional acoustic features on held-out dates using the same classifier selection procedure. Additional tests held out entire months or evaluated models trained on earlier years. In an additional analysis, we measured spectral shape, pitch, and the timing of amplitude peaks. We used within-date permutation tests to assess caller differences after accounting for recording date, clip duration, sound level, and the spectrum of quiet frames, then assessed whether the direction of those differences recurred between pairs of males on held-out dates.

\section*{Methods}

\subsection*{Field recordings and caller annotation}

Lara M. Southern collected the recordings during daily focal follows of the habituated Rekambo chimpanzee community in Loango National Park, Gabon. Sampling covered 16 non-consecutive months between 2018 and 2020. Pant-hoots from 11 adult males were recorded opportunistically using a Zoom H4n portable recorder at 44.1~kHz and 16-bit resolution with a Sennheiser ME66/K6 directional microphone \cite{southern2025}. Caller identity was established using contemporaneous visual observation and the associated field notes. Southern annotated the calls in Praat~\cite{boersma2001}, reviewed the labeled clips, and edited their boundaries. The field-protocol agreement reported previously applies to a different study \cite{southern2025}. This corpus has no independent estimate of caller-label or boundary agreement.

\begin{figure}[!htb]
\centering
\includegraphics[width=\linewidth]{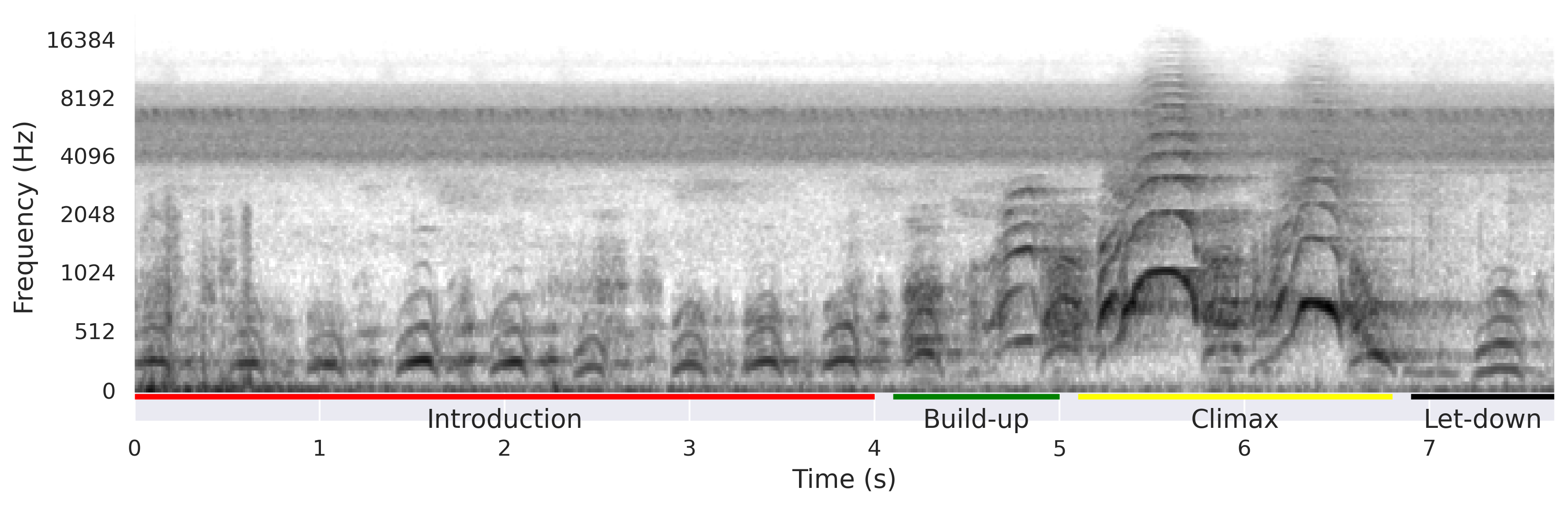}
\caption{\textbf{Example of the four pant-hoot phases.} Spectrogram of a call from Chinois (CHI), with the introduction, build-up, climax, and let-down marked below the time axis. Phase boundaries illustrate the call structure.}
\label{fig:pant-hoot-phases}
\end{figure}

The corpus was curated from pant-hoots produced during travel. Retained calls had a clearly identifiable climax, and clips were manually reviewed and trimmed to remove non-target material such as spoken recording notes. Each edited clip included the climax and any call sounds that remained before or after it. Feature extraction and model training used these clips without phase-level labels. The source corpus comprised 521 clips, with 15--101 clips per caller and a mean duration of 5.88~s (range 0.88--21.07~s), totaling approximately 51 minutes. Table~\ref{tab:caller-cohort} gives the caller demographics and clip coverage. Figure~\ref{fig:pant-hoot-phases} illustrates the phases of an example pant-hoot.

\begin{table}[!htb]
\centering
\caption{Demographics and pant-hoot coverage for the Rekambo males. Age estimates refer to 2019 and rank is the relative dominance rank recorded in the earlier corpus description. All individuals were male. Source counts precede the eligibility and shared-audio exclusions. Durations refer to the 501 clips in the analysis cohort.}
\label{tab:caller-cohort}
\small
\setlength{\tabcolsep}{4.5pt}
\begin{tabular}{@{}lrrrrrr@{}}
\toprule
 & & & \multicolumn{2}{c}{Clips} & \multicolumn{2}{c}{Duration (s)} \\
\cmidrule(lr){4-5}\cmidrule(lr){6-7}
Caller & Age (years) & Rank & Source & Included & Mean (SD) & Range \\
\midrule
Arnold (ARN) & 16 & 11 & 44 & 43 & 7.39 (4.05) & 1.90--20.31 \\
Chenge (CHE) & 23 & 5 & 38 & 37 & 4.44 (2.68) & 1.47--13.60 \\
Chinois (CHI) & 27 & 2 & 50 & 48 & 7.22 (3.52) & 1.47--17.90 \\
Freddy (FRE) & 21 & 4 & 53 & 53 & 4.47 (2.12) & 1.56--12.20 \\
Gump (GUM) & 18 & 10 & 15 & 13 & 4.64 (2.30) & 2.34--9.61 \\
Littlegrey (LIT) & 20 & 7 & 65 & 63 & 5.67 (2.55) & 0.98--14.09 \\
Louis (LOU) & 26 & 3 & 49 & 46 & 5.72 (2.91) & 1.19--13.35 \\
Ngonde (NGO) & 18 & 8 & 35 & 33 & 5.85 (2.60) & 0.88--11.53 \\
Orion (ORI) & 17 & 9 & 21 & 21 & 7.15 (4.76) & 1.14--21.07 \\
Pandi (PAN) & 21 & 1 & 101 & 96 & 6.24 (2.91) & 1.68--14.54 \\
Thea (THE) & 20 & 6 & 50 & 48 & 4.95 (2.07) & 1.05--10.99 \\
\midrule
Total & -- & -- & 521 & 501 & 5.84 (3.09) & 0.88--21.07 \\
\bottomrule
\end{tabular}
\end{table}

\subsection*{Ethics and field authorizations}

The recordings were collected through non-invasive observation. The field-study documentation classified the work as non-animal experimentation under the German animal welfare framework and records that animal-experiment approval was unnecessary. The Gabonese National Park Agency (ANPN) and the National Centre for Scientific and Technological Research (CENAREST) authorized the field research in Loango National Park. Observers completed a five-day quarantine, wore face masks near the chimpanzees and maintained an eight-meter minimum distance.

\subsection*{Eligibility, recording-date groups, and evaluation}

We excluded two exact duplicate copies and ten clips with unverified dates. After the initial benchmark, we aligned waveforms from 47 cross-folder pairs sharing a date and a complete timestamp (Appendix~\ref{app:shared-audio-screen}). In four pairs the shorter clip matched part of the longer clip. We excluded both clips in each pair because the shared waveform could not establish the target caller. After these exclusions, the analysis cohort comprised 501 clips from all 11 males on 85 dates across 14 of the 16 field sampling months. We kept the original five folds, with all clips from each date held out together.

\subsection*{Acoustic representations and classifiers}

We downmixed the audio to mono and resampled it to 16~kHz for mel-frequency cepstral coefficients (MFCCs), ECAPA-TDNN, and AVES-bio, and to 32~kHz for Perch 2.0. Acoustic representations comprised:
\begin{itemize}
\item \textbf{MFCCs.} Twenty nonzero-order coefficients calculated from 25-ms Hann-windowed frames at a 10-ms hop with 40 mel filters. Per-clip summaries comprised coefficient means, standard deviations, and first-difference standard deviations.
\item \textbf{ECAPA-TDNN.} Whole-clip embeddings from a frozen human speaker-verification model pretrained on VoxCeleb \cite{desplanques2020}.
\item \textbf{Perch 2.0.} Frozen 1,536-dimensional embeddings from a multi-taxon bioacoustic encoder \cite{perch2025}. Five-second input windows covered the clip, with centered padding for short clips and evenly spaced full windows for longer clips. Unit-normalized window embeddings were averaged. The short-window variant used overlapping 2.5-s excerpts padded to the same five-second input.
\item \textbf{AVES-bio.} Frozen animal audio embeddings formed by averaging the final-layer frame representations across each clip \cite{hagiwara2022}.
\end{itemize}

\subsection*{Performance evaluation}

Each clip contributed one prediction from a model fitted without its outer recording-date fold. All primary representations were evaluated on the same clips. We pooled the held-out predictions across folds. Accuracy is the proportion of correct predictions. For each caller, F1 is the harmonic mean of precision and recall. Macro-F1 averages those scores equally across callers, and balanced accuracy is mean per-caller recall.

We estimated 95\% percentile confidence intervals from 5,000 bootstrap resamples of entire recording dates, retaining all observations from each sampled date. Paired comparisons used the same date draws across representations. These intervals are conditional on the fitted held-out predictions.

\subsection*{Experimental Setup}

We extracted the frozen neural embeddings on an NVIDIA L4 GPU and fitted the classifiers and ran the statistical analyses on the CPU. The evaluation used Python 3.12 and scikit-learn 1.6.1. Neural inference used PyTorch 2.6.0 with CUDA 12.4 or ONNX Runtime 1.20.2, depending on the encoder. 

We compared conventional cepstral and measured acoustic features with frozen ECAPA-TDNN, AVES-bio and Perch embeddings. The measured acoustic baseline used the pitch, spectral and temporal summaries described in Appendix~\ref{app:cue-family-methods}. In each outer training set, three inner folds grouped by recording date selected the settings by pooled macro-F1 over an identical 24-configuration grid for each representation. We varied the SVM kernel (linear or RBF), regularization $C$ (0.001, 0.01, 0.1, 1, 10 or 100) and class weights (uniform or inverse-frequency). The RBF bandwidth used the scikit-learn scale convention. Feature scaling and median imputation of missing acoustic measurements used the fitting portion of each inner or outer fold. As a secondary check, a fixed inverse-frequency-weighted RBF SVM with $C=1$ was applied to each representation. We also retained the earlier nested fusion search as a separate pipeline comparison (Appendix~\ref{app:fusion}).

\subsection*{Recognition controls}

The primary benchmark holds out entire recording dates. In an additional analysis, we held out each of the 14 calendar months represented in the analysis cohort. For each held-out month, we also excluded the seven calendar days immediately before and after the month from training. All 11 callers remained in each training set. For Perch and MFCCs, the nested analysis kept the same SVM grid and used three inner folds grouped by calendar month. We pooled predictions across the held-out months and resampled whole months for uncertainty intervals (Appendix~\ref{app:month-holdouts}).

We repeated nested Perch and MFCC evaluation on ten alternative date-grouped outer partitions, with the original 24-setting grid (Appendix~\ref{app:date-folds}). We also tested two-caller assignment using recordings of both candidate callers on the same date, with paired training on other shared dates (Appendix~\ref{app:same-date-validation}). We also varied training size and tested forward-year splits~(Appendix~\ref{app:chronological-training}). Input controls tested editing and bandwidth (Appendix~\ref{app:editing-bandwidth}) and restricted calls to selected time excerpts or frequency bands (Appendix~\ref{app:waveform-methods}). The additional acoustic measurements assess the repeatability of spectral and temporal properties of the recordings separately from the classification benchmark (methods in Appendix~\ref{app:repeatability-methods}, results in Appendix~\ref{app:repeatability-results}).

\FloatBarrier
\section*{Results}

\subsection*{Recognizing callers on held-out recording dates}

\begin{figure}[!htb]
\centering
\includegraphics[width=\linewidth]{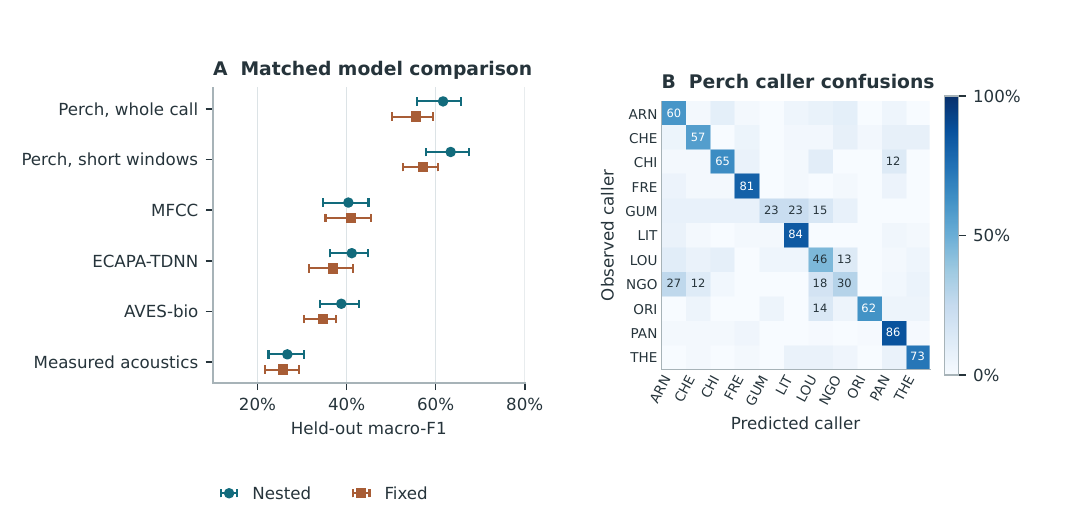}
\caption{\textbf{Caller recognition in the analysis cohort.} (A) Macro-F1 for a fixed class-weighted RBF SVM and an identical nested head search across representations. Bars show 95\% date-bootstrap intervals. (B) Whole-call Perch with nested head selection. Rows represent the observed caller, columns represent the predicted caller, and the color scale shows the percentage of each observed caller's clips.}
\label{fig:recognition-reviewed}
\end{figure}

On 501 clips from 11 males across 85 dates, nested whole-call Perch reached 61.7\% macro-F1 and 67.7\% accuracy (Table~\ref{tab:recognition-reviewed} and Figure~\ref{fig:recognition-reviewed}). Nested selection increased macro-F1 by 6.1 points (95\% paired interval, 1.1 to 10.7) over the fixed head. Its paired macro-F1 gains were 21.3 points (95\% interval, 15.4 to 26.5) over MFCCs, 20.5 (14.3 to 26.1) over ECAPA-TDNN, 22.9 (16.2 to 28.7) over AVES-bio, and 35.0 (28.4 to 40.1) over measured acoustics. Short-window Perch reached 63.4\%, a paired change of 1.7 points ($-2.5$ to $+5.8$).

Recall for the original whole-clip Perch pipeline was 60.5\% (ARN), 56.8\% (CHE), 64.6\% (CHI), 81.1\% (FRE), 23.1\% (GUM), 84.1\% (LIT), 45.7\% (LOU), 30.3\% (NGO), 61.9\% (ORI), 86.5\% (PAN) and 72.9\% (THE). Per-caller clip counts ranged from 13 to 96 (Table~\ref{tab:caller-cohort}).

\begin{table}[!htb]
\centering
\caption{Caller recognition in the analysis cohort (501 clips). Figures are percentages. The later bandwidth control resamples via 16~kHz before returning to the required 32~kHz. Macro-F1 intervals resample test dates while keeping the fitted models and caller roster fixed.}
\label{tab:recognition-reviewed}
\small
\setlength{\tabcolsep}{5pt}
\begin{tabular}{@{}lrr@{}}
\toprule
Representation & Accuracy & Macro-F1 [95\% CI] \\
\midrule
Perch 2.0, original whole clip & 67.7 & 61.7 [55.8--65.7] \\
Perch 2.0, via 16 kHz & 69.9 & 65.5 [59.5--69.4] \\
Perch 2.0, short windows & 68.9 & 63.4 [57.7--67.5] \\
MFCCs & 43.9 & 40.4 [34.7--44.9] \\
ECAPA-TDNN & 44.3 & 41.2 [36.2--44.9] \\
AVES-bio & 44.7 & 38.8 [34.0--42.7] \\
Measured acoustics & 29.7 & 26.7 [22.5--30.5] \\
\bottomrule
\end{tabular}
\end{table}

\subsection*{Temporal and recording-context controls}

Across the ten repeated nested partitions, Perch macro-F1 ranged from 58.3\% to 62.6\% (median 61.1\%), and MFCC macro-F1 ranged from 35.5\% to 41.5\% (median 39.1\%).

In a separate two-caller task, we assigned two same-date recordings to the supplied caller identities using paired differences estimated on other dates. The analysis pooled clips per caller-date and covered 262 comparisons from 46 pairs across 61 test dates. Date-weighted assignment agreement was 91.0\% for Perch (95\% date-bootstrap interval, 85.1 to 96.0) and 69.7\% for MFCCs (60.8 to 78.0). Because the candidate pair was supplied, these scores describe a different task from eleven-way classification.

With buffered calendar-month holdouts, nested Perch reached 60.7\% macro-F1 (95\% month-bootstrap interval, 55.7 to 62.7) and MFCCs reached 38.1\% (33.9 to 40.8). Chronological forward-year tests with a fixed Perch head yielded 41.8\% in 2019 and 47.0\% in 2020. These tests differed in training size and test-caller coverage.

The within-date permutation test yielded 56.8\% observed caller-date macro-F1 against a 10.2\% null median. Perch embeddings retrieved clips from the same date with an AUC of 0.61, even when candidates came from other callers. On 421 matched clips, the fixed head yielded 17.8\% macro-F1 on quiet excerpts and 47.6\% on loud excerpts. Sustained periodic sound was present in 252 quiet excerpts (Appendix~\ref{app:quiet-audit}), and its source was unverified.

\subsection*{Sensitivity to input and model configuration}

Log clip duration alone yielded 8.8\% macro-F1 with the fixed head. On 443 matched clips, Perch retained 50.2\% with the same excerpt duration and padding amount in all clips, and 49.3\% when repeating the excerpt to fill the model window. The bandwidth-matched Perch pipeline scored 65.5\% with nested selection, a paired increase of 3.8 points (95\% interval, 1.3 to 6.2) over the original whole-clip pipeline. Appendix~\ref{app:aves-cnn} reports the AVES layer search and the randomly initialized CNN sanity check.

Appendix~\ref{app:cue-family-results} reports how each acoustic feature family contributed to classification. Appendix~\ref{app:pairwise-cues} compares those families for individual caller pairs, and Appendix~\ref{app:waveform-results} reports recognition after restricting the waveform to selected time excerpts or frequency bands.

\section*{Discussion}

This section discusses how reliably the classifier identified the 11 known adult males. We then examine which differences in spectral shape, pitch, and timing recurred between callers across recording dates. We relate these findings to earlier studies, consider how recording conditions may have influenced them, and discuss how possible playback experiments could test whether chimpanzees use these cues to recognize familiar callers.

\subsection*{Identifying callers across recording dates}

With the same classifier selection procedure, whole-clip Perch embeddings achieved 61.7\% macro-F1 on held-out dates, compared with 40.4\% for mel-frequency cepstral coefficients (Table~\ref{tab:recognition-reviewed}). Perch reached 60.7\% when whole months and a seven-day buffer on either side were excluded from training. Holding out a month therefore had little effect on the pooled score in this cohort. The model identified 23.1\% of Gump's calls and 86.5\% of Pandi's, the males with the fewest and the most retained clips, respectively. A separate test supplied the identities of two males recorded on the same date and asked which set of recordings belonged to each. After pooling clips for each male on that date, Perch assigned the pair correctly with 91.0\% date-weighted agreement. This comparison controls for conditions shared across the date, although the two males could still have been recorded in different places or parties. With classifier settings fixed throughout, recognition was poorer in forward-year tests than on the original date folds. Training size and caller coverage also changed, leaving the contribution of elapsed time uncertain.

We also examined how the classifier responded when we removed the 250--500~Hz band. With overall level matched, removing the band only at test time lowered fixed-classifier macro-F1 from 55.7\% to 50.2\%. When we refitted the classifier on recordings with the same band removed, it reached 55.5\% (Appendix~\ref{app:waveform-results}). Other frequencies therefore retained enough information to recover much of the original performance. The initial loss can reflect both the information removed and the change to the input of an already fitted system. In the separate bandwidth check, resampling via 16~kHz increased macro-F1 from 61.7\% to 65.5\% when classifier settings were selected separately for each input condition (Table~\ref{tab:recognition-reviewed}). Differences in pretraining, embedding size, and pooling also limit what can be inferred from Perch's advantage. Perch was pretrained on audio that included mammals~\cite{perch2025}.

\subsection*{Acoustic differences between callers}
The clearest indicator of repeatability concerned spectral shape. After accounting for recording date, clip duration, overall level, and the spectrum of quiet frames, several spectral measures, median tracked pitch, and measures of peak timing differed among callers in permutation tests corrected across 29 measurements. To assess what these differences predicted, we estimated the ordering of two males on other dates and compared it with their adjusted measurements on a held-out date. With each date weighted equally, agreement was 74.7\% for spectral entropy (95\% date-bootstrap interval, 67.4--81.8\%) and 69.4\% for relative 250--500~Hz energy (61.6--76.7\%). Males therefore showed recurring differences in how evenly energy was spread across frequencies and in the share concentrated at low frequencies (Appendix Figures~\ref{fig:acoustic-ordering}A and~\ref{fig:caller-date-evidence}A,B). The low-frequency result also persisted when we varied the band edges or trimmed the ends of the clips (Appendix~\ref{app:measurement-sensitivity}). Its acoustic source remains unresolved.

Median tracked pitch showed 63.5\% ordering agreement. The result for the spacing of amplitude peaks depended more strongly on how peaks were detected. On the same 45 dates, changing the minimum prominence required to count a peak gave agreements ranging from 57.3\% to 72.6\%. Several acoustic properties may therefore distinguish callers, but assigning each pair its own best-performing feature family improved agreement by only 0.8 percentage points over using one family across pairs (95\% paired interval, $-4.7$ to $7.4$, Appendix~\ref{app:pairwise-cues}). Whether particular males are distinguished by different combinations of pitch, spectral shape, and timing remains an open question.

\subsection*{Context from related studies}

Earlier chimpanzee studies documented individual differences in pant-hoots and found that identity information varied across call phases \cite{marler1975,mitani1996,fedurek2016,desai2022}. The present study adds evidence that particular acoustic differences recur when the same males are compared on separate dates within one behavioral context. Our excerpts were selected for an identifiable climax, and their phases were not annotated for this analysis. An effect in the middle of a retained clip therefore cannot be assigned to the climax. Leroux et al.\ distinguished three chimpanzees using randomly partitioned vocal elements \cite{leroux2021}. Identifying 11 known males on entirely held-out dates asks how well identity information transfers between recording days. Studies in capuchins, marmosets, and birds illustrate how the choice of caller roster, call type, and test recording changes the interpretation of a score \cite{vega2025,phaniraj2023,sarkar2023,stowell2019individual}. Table~\ref{tab:animal-vocal-ml} gives these details for each comparison.

\begingroup
\small
\setlength{\tabcolsep}{3pt}
\renewcommand{\arraystretch}{1.08}
\begin{longtable}{@{}>{\raggedright\arraybackslash}p{0.115\linewidth}>{\raggedright\arraybackslash}p{0.116\linewidth}>{\raggedright\arraybackslash}p{0.225\linewidth}>{\raggedright\arraybackslash}p{0.193\linewidth}>{\raggedright\arraybackslash}p{0.135\linewidth}>{\raggedright\arraybackslash}p{0.151\linewidth}@{}}
\caption{\textbf{Acoustic identification and attribution of calls to individual animals.} Selected studies illustrate acoustic caller identification or attribution across species. Scores describe each study's own task, data, and evaluation protocol. For the present study, acoustic agreement is the percentage of pairwise comparisons with the predicted ordering, with dates weighted equally. ID denotes identification. NR denotes a detail not reported for the evaluation shown.}\label{tab:animal-vocal-ml}\\
\toprule
Study & Task & Recording source, sample size, and method & Evaluation split and safeguards & Reported result & Evaluation limitation \\
\midrule
\endfirsthead
\caption[]{\textbf{Acoustic identification and attribution of calls to individual animals} (continued).}\\
\toprule
Study & Task & Recording source, sample size, and method & Evaluation split and safeguards & Reported result & Evaluation limitation \\
\midrule
\endhead
\midrule
\endfoot
\bottomrule
\endlastfoot
Fedurek et al. \cite{fedurek2016} &
Caller ID (one-versus-rest), age, rank, context &
Wild Sonso chimpanzees, Budongo, Uganda. 681 phases from 221 pant-hoots, 10 male callers. Phase-wise SVMs. &
80/20 split after separate five-fold tuning on about 10\% of the data. One segment per source sequence per run. &
Introduction and climax most informative for caller ID. &
Phase-specific binary identity comparisons. Grouping by recording or date NR. \\
\addlinespace[3pt]
Leroux et al. \cite{leroux2021} &
Caller ID &
Wild Sonso chimpanzees, Budongo, Uganda. 3 callers, 195 elements (93 screams, 61 introductions, 41 climaxes). DeepTone and SVM. &
500 random 75/25 partitions of vocal elements. &
Mean F1 0.906 and accuracy 91.0\%. &
Three callers. Separation by call bout, recording or date NR. \\
\addlinespace[3pt]
Vega-Hidalgo et al. \cite{vega2025} &
Caller ID by call type &
Wild white-faced capuchins, Taboga, Costa Rica. 1,609 peeps and twitters from 16 and 10 identified callers, respectively, plus unknown labels. &
50 random splits with 10 test recordings per individual. &
Perch mean F1 0.61--0.66 across call types. &
Grouping by original focal recording or day NR. \\
\addlinespace[3pt]
Stowell et al. \cite{stowell2019individual} &
Caller ID &
Wild Czech birds. Chiffchaffs had 6,238 song-bout files from 13 males within year and 525 from 10 males across years. Also tested tree pipits and little owls. &
Held out later days or a subsequent year. Tested background-only and mixed-background audio. &
Chiffchaff AUC above 0.85 within year and about 0.60 across years. &
Within-year and across-year tests used different rosters and sample counts. \\
\addlinespace[3pt]
Phaniraj et al. \cite{phaniraj2023} &
Caller ID within each call type &
Captive marmosets, Z\"urich. 1,207 trills (16 callers), 1,374 phees (10), 4,419 food calls (18). Hierarchical AdaBoost. &
Ten-fold cross-validation on SMOTE-balanced sets of 4,528, 3,350 and 15,372 examples, respectively. &
Mean precision 94.42\% (trills), 92.57\% (phees), 87.21\% (food calls). &
Session grouping and whether synthetic oversampling was confined to training folds NR. \\
\addlinespace[3pt]
Sarkar and Magimai.-Doss \cite{sarkar2023} &
Caller detection (one-versus-rest) &
Captive infant marmosets, Zhang et al. corpus. 350 ten-minute files, 72,921 segments, 11 call types, 10 callers. Frozen speech embeddings. &
70/20/10 train/validation/test, five-fold evaluation. Embedding statistics pooled within caller groups. &
Best macro-AUC 79.16\%, scored per caller group. &
Scores use pooled segments. Recording and date grouping NR. \\
\addlinespace[3pt]
Bermant et al. \cite{bermant2019} &
Caller ID &
Wild sperm whales, Dominica. 516 codas, 258 per whale. Recurrent networks. &
The caller-ID evaluation used all labeled codas. &
99.4\% caller accuracy on full set. &
Two whales. No separate caller-ID holdout. \\
\addlinespace[3pt]
Wu et al. \cite{wu2025marmoset} &
Within-pair caller attribution &
Captive marmosets, Landman et al. corpus. About 20 h dual-channel audio, 10 pairs. Two-stream Transformer. &
Entire pairs assigned to train/dev/test (8/1/1). An unlabeled family corpus provided pretraining audio. &
81.2\% caller attribution accuracy. &
One test pair. Two-way choice using paired microphones. \\
\addlinespace[3pt]
\textbf{This study} &
Known-caller ID and acoustic repeatability &
Wild Rekambo chimpanzees, Gabon. 501 travel pant-hoot clips, 11 adult males, 85 dates. Eight-male subset, 434 clips on 84 dates (recognition results in Appendix Table~\ref{tab:eight-caller-nested}). Frozen embeddings, SVMs, and acoustic measures. &
Five outer and three inner folds by date. Duplicates and confirmed shared-audio pairs excluded. Cue ordering tested on shared held-out dates. &
Perch macro-F1 61.7\%. Pairwise ordering agreement 74.7\% for spectral entropy and 69.4\% for relative 250--500~Hz energy. &
Known males in one community and context. Recording conditions may vary by caller. \\

\end{longtable}
\endgroup

\subsection*{Limitations}

The analysis cohort comprises 11 known adult males from one habituated community, recorded during travel. Adult males pant-hoot more often than adult females \cite{kalan2019dimorphism}. The extent to which the same acoustic differences distinguish females, or persist when a male calls in a different behavioral context, remains unknown. For some pairs, both males were recorded on only a few of the same dates, and the dates eligible for analysis depended on whether pitch or peak spacing could be measured. The acoustic analyses were exploratory. Their bootstrap intervals describe variation across the sampled dates for the fitted comparisons and callers.

One observer identified the callers and curated the clips. Other voices could be present, and independent agreement on caller identity and call boundaries was not measured. Location, party composition, and microphone distance could also recur with a particular caller. Adjusting for quiet-frame spectra addresses part of this variation, but quiet excerpts sometimes contained sustained periodic sound of unknown origin. The available metadata could not support a verified background-only or location-held-out test. For passive acoustic monitoring, performance on continuous recordings would also depend on detecting calls, handling overlap, and recognizing when the caller is outside the known roster.

\Needspace{7\baselineskip}
\section*{Conclusion and future directions}

In this study, recordings of travel pant-hoots distinguished known Rekambo males across recording dates and revealed repeatable differences in how energy was distributed across frequencies. Relative energy between 250 and 500~Hz is a candidate cue for individual recognition because its ordering between males recurred across dates and it can be varied experimentally while preserving call timing. Whether chimpanzees use this difference to recognize a familiar caller remains a behavioral question.

A playback experiment could first establish whether listeners match unmodified calls to familiar males. The relative energy in the 250--500~Hz band of one male's call could then be shifted toward the range observed for the other male while preserving timing and matching overall playback level. A shift in caller choices toward the second male, compared with sham-processed versions of the same calls, would support a role for this spectral cue in recognition. Independent recordings could test whether the same differences persist across locations, communities, and behavioral contexts. Recording session identifiers, microphone distance, and nearby callers would help separate vocal variation from recording conditions. A blinded second observer could label independently assessable clips and mark call boundaries and overlapping voices. This would allow us to quantify caller agreement with Cohen's kappa and repeat the analysis after excluding confirmed overlaps.

\section*{Data availability}

Pant-hoot recordings and associated metadata, including caller identity and recording context, are available for non-commercial research on reasonable request to the corresponding author. 


\section*{Acknowledgments}
We are deeply saddened by the loss of our colleague, supervisor and co-author Gunther Heidemann, whose contributions to this work were invaluable. This paper is dedicated to his memory and lasting impact on bridging the field of machine learning and animal communication. We are very grateful to the Agence Nationale des Parcs Nationaux (ANPN) and the Centre National de la Recherche Scientifique et Technique (CENAREST) of Gabon for their permission to conduct research in the Loango National Park. We are indebted to the whole Ozouga Research Team (past and present) for their continuous support and efforts in data collection and day-to-day fieldwork, and the steady support of the Comparative BioCognition group. Finally, we would like to express our sincere thanks to Tobias Deschner, director of the Ozouga Chimpanzee Project, for making this research possible.
\section*{Funding}
This research was funded by the Research Training Group (RTG) in ``Computational Cognition'' (GRK2340) provided by the Deutsche Forschungsgemeinschaft (DFG), Germany, and an EU-Consolidator grant (772000, TurnTaking) to S.P. of the European Research Council (ERC) under the European Union’s Horizon 2020 research and innovation program.
\section*{Author contributions}
Idea: S.P.; Conceptualization, S.P., Y.B., L.S. and U.K.; Methodology, Y.B., L.S. and S.P.; Data Curation, L.S. and Y.B.; Investigation, Y.B.; Software, Y.B.; Visualization, Y.B.; Writing – Original Draft, Y.B. and L.S.; Writing – Review \& Editing, Y.B., L.S., and S.P.; Funding Acquisition, and Shaping of the manuscript, S.P.; Resources, S.P. and G.H.; Supervision, S.P. and G.H. Gunther Heidemann is deceased.
\section*{Competing interests}
The authors declare no competing interests.

\bibliography{references}

\clearpage
\appendix
\setcounter{secnumdepth}{3}

\counterwithin*{figure}{section}
\counterwithin*{table}{section}
\renewcommand{\thefigure}{\thesection\arabic{figure}}
\renewcommand{\thetable}{\thesection\arabic{table}}
\renewcommand*{\theHfigure}{appendix.\thesection.\arabic{figure}}
\renewcommand*{\theHtable}{appendix.\thesection.\arabic{table}}

\section{Recording eligibility and caller coverage}
\label{sec:appendix}

\subsection{Screening for shared audio across callers}
\label{app:shared-audio-screen}

We grouped recording timestamps by date, hour, minute and second, accepting both six- and eight-digit date forms. We compared the 47 pairs with a complete matching timestamp and different folder labels. We converted both clips to mono at 44.1~kHz and slid the shorter waveform across the longer one at sample resolution. At each offset, we mean-centered and normalized the waveforms before computing their correlation. We also screened for partial overlap by aligning up to two-second probes from the start, center and end of the shorter clip. A correlation of at least 0.97 flagged a match. Four pairs passed the full-shorter-clip screen, with peak correlations from 0.992 to 1.000, and the partial-overlap screen flagged no additional pairs. We excluded all eight clips. The audit was restricted to complete shared timestamps. 

\subsubsection{Effect of excluding recordings with shared audio}

Before the audit, matched nested whole-call Perch gave 62.6\% macro-F1 across 509 clips. On the 501 clips retained after the audit, the earlier held-out predictions yielded 63.0\%. Repeating all training and inner-fold selection after excluding the eight clips gave 61.7\% on those same 501 clips, a paired difference of $-1.4$ percentage points (95\% date-bootstrap interval, $-3.5$ to $+1.0$). This comparison holds the evaluation clips and their date folds fixed. The original and refitted predictions are each conditional on their respective training sets.

\subsection{Coverage by analysis}

Table~\ref{tab:analysis-coverage} gives the number of eligible dates and the unit of observation for each analysis.

\begin{table}[!htbp]
\centering
\caption{Coverage of the date-matched analyses. The per-clip recognition fold remains the primary recognition unit. Complete cases and shared dates are analysis-specific.}
\label{tab:analysis-coverage}
\small
\begin{tabular}{p{0.39\linewidth} p{0.38\linewidth} r}
\toprule
Analysis & Observation used for evaluation & Dates \\
\midrule
Primary recognition & 501 held-out clips & 85 \\
Restricted label permutation & 219 caller-date cells & 65 \\
Relative 250--500~Hz energy & Caller-date medians on shared dates & 65 \\
Median inter-peak spacing & Caller-date medians with measurable gaps & 55 \\
Peak-detector sensitivity & Same eligible clips for all timing settings & 45 \\
Early, middle and late spectra & Same eligible caller dates for all positions & 59 \\
Nested cue family comparison & 93 pair-date observations from 15 pairs & 43 \\
\bottomrule
\end{tabular}
\end{table}

\subsection{Recognition in the eight-caller subset}

We repeated the benchmark with eight callers because some recordings from ORI, GUM and NGO had uncertain labels. Their recalls under the eleven-caller model were 61.9\%, 23.1\% and 30.3\%, respectively. LOU was retained and had the third-lowest recall (45.7\%). We used the same shared-audio exclusions, recording-date folds and classifier grid for the analyses with 11 and eight callers. Table~\ref{tab:eight-caller-nested} reports nested results for the eight-caller subset. Table~\ref{tab:appendix-roster-metrics} compares fixed-head macro-F1 and nested balanced accuracy for both rosters. On the 434 clips from the eight-caller subset, the whole-call Perch model trained on all 11 callers achieved 71.1\% macro-F1 (Figure~\ref{fig:recognition-reviewed}B). We averaged F1 over the eight caller labels and counted predictions of the three excluded callers as errors. Training and evaluating whole-call Perch with the eight-caller roster gave 72.4\% on the same clips.

\begin{table}[!htbp]
\centering
\caption{Additional eight-caller results on 434 clips using the original date folds and nested SVM grid. Intervals resample dates conditional on fitted predictions and this caller roster. Values are percentages.}
\label{tab:eight-caller-nested}
\small
\begin{tabular}{@{}lrr@{}}
\toprule
Representation & Accuracy & Macro-F1 [95\% CI] \\
\midrule
Perch 2.0, original whole clip & 74.4 & 72.4 [66.5--76.9] \\
Perch 2.0, short windows & 72.1 & 71.1 [66.1--74.7] \\
MFCCs & 47.9 & 45.1 [39.7--49.4] \\
ECAPA-TDNN & 52.3 & 49.4 [43.9--54.3] \\
AVES-bio & 51.2 & 48.8 [43.3--52.6] \\
Measured acoustics & 33.2 & 32.2 [26.9--36.5] \\
\bottomrule
\end{tabular}
\end{table}

\begin{table}[!htbp]
\centering
\caption{Fixed-head macro-F1 and nested balanced accuracy by caller roster. Values are percentages. Balanced accuracy is mean per-caller recall.}
\label{tab:appendix-roster-metrics}
\small
\setlength{\tabcolsep}{5pt}
\begin{tabular}{@{}lrrrr@{}}
\toprule
 & \multicolumn{2}{c}{11 callers (501 clips)} & \multicolumn{2}{c}{8 callers (434 clips)} \\
\cmidrule(lr){2-3}\cmidrule(lr){4-5}
Representation & Fixed macro-F1 & Balanced acc. & Fixed macro-F1 & Balanced acc. \\
\midrule
Perch 2.0, whole call & 55.6 & 60.7 & 72.5 & 72.2 \\
Perch 2.0, short windows & 57.2 & 62.3 & 70.0 & 70.9 \\
MFCCs & 40.9 & 41.7 & 48.4 & 45.1 \\
ECAPA-TDNN & 36.9 & 40.0 & 48.1 & 49.1 \\
AVES-bio & 34.6 & 38.6 & 49.0 & 49.0 \\
Measured acoustics & 25.7 & 27.2 & 34.1 & 32.0 \\
\bottomrule
\end{tabular}
\end{table}

\FloatBarrier
\section{Caller recognition across recording dates}
\label{app:recognition-dates}

\subsection{Original and repeated date-grouped folds}
\label{app:date-folds}

Table~\ref{tab:per-fold-performance} gives performance for each of the five original test folds.

\begin{table}[!htb]
\centering
\caption{Per-fold performance of the equal-budget nested whole-call Perch model. Macro-F1 and balanced accuracy each use callers present in that fold's held-out set.}
\label{tab:per-fold-performance}
\small
\begin{tabular}{rrrrrrr}
\toprule
Fold & Clips & Dates & Callers & Accuracy (\%) & Balanced acc. (\%) & Macro-F1 (\%) \\
\midrule

1 & 98 & 17 & 10 & 73.5 & 66.2 & 62.8 \\
2 & 100 & 17 & 11 & 71.0 & 65.5 & 59.0 \\
3 & 102 & 17 & 11 & 59.8 & 59.9 & 60.5 \\
4 & 102 & 18 & 11 & 65.7 & 55.9 & 55.1 \\
5 & 99 & 16 & 10 & 68.7 & 63.8 & 66.2 \\
\bottomrule
\end{tabular}
\end{table}

The 61.7\% whole-clip Perch benchmark had a 60.9\% date-bootstrap median. The nested head increased macro-F1 by 6.1 points over the fixed head (95\% paired interval, 1.1 to 10.7). All intervals resample dates conditional on fitted predictions.

For the repeated nested benchmark, ten seeded stratified grouped splits assigned entire recording dates to five outer folds. We matched the splits for Perch and MFCCs and repeated the original 24-setting SVM selection inside the three inner date-grouped folds. These repeats reuse the same recordings and callers. Their score ranges describe sensitivity to reassignment of the observed dates. Across the ten repeated nested partitions, Perch macro-F1 ranged from 58.3\% to 62.6\% (median 61.1\%), and MFCC macro-F1 ranged from 35.5\% to 41.5\% (median 39.1\%).

\subsection{Same-date two-caller assignment}
\label{app:same-date-validation}

For the additional same-date task, we first averaged each representation across clips of one caller on one date. Each test date remained in its original outer fold. For a pair of callers sampled on a test date, we estimated the expected difference of their vectors from their other shared dates outside the test fold. At least three shared training dates were required. We scaled features by their training-fold standard deviations across caller-date cells. We assigned the two held-out vectors to the supplied pair of identities according to which assignment agreed with the direction of their estimated difference (positive dot product). Numerical ties received half credit. This design matches the callers by date during both fitting and evaluation. Their recording locations, party compositions and microphone conditions can still differ within a day.

All 11 males appeared in 262 eligible comparisons from 46 pairs over 61 held-out dates. We averaged agreement within each date and weighted dates equally. The 95\% intervals used 5,000 resampled test dates conditional on this roster and the fitted comparisons. Perch agreement was 91.0\% (85.1 to 96.0) and MFCC agreement was 69.7\% (60.8 to 78.0). Chance agreement under equiprobable swapping of the supplied assignments is 50\%.

\subsection{Buffered calendar-month holdouts}
\label{app:month-holdouts}

Every eligible clip was predicted once across 14 calendar-month test sets. For each test month, the buffer excluded audio from the seven calendar days immediately preceding the first day and the seven immediately following the last day. Each outer training set contained all 11 callers. The three inner folds each held out entire calendar months from the remaining training data. Feature scaling and SVM fitting used the relevant training set only. We calculated pooled macro-F1 over all 501 clips and resampled whole test months 5,000 times, conditional on the fitted predictions and caller roster.

For nested heads, Perch yielded 60.7\% macro-F1 (95\% month-bootstrap interval, 55.7 to 62.7) and MFCCs yielded 38.1\% (33.9 to 40.8). The paired difference was 22.7 points (18.2 to 25.6). With the fixed head, Perch yielded 54.2\% and MFCCs yielded 37.6\%. Recorded contexts can persist beyond the seven-day buffer and across months.

\subsection{Forward-year tests, training size and recording-date controls}
\label{app:chronological-training}

The fixed Perch model also underwent ten seeded stratified grouped splits, forward-year tests trained only on dates before the test year, and a learning curve using random subsets of the outer training dates. The learning curve used 20 draws per fractional sample size and kept all callers represented. We report the variation across alternative splits. A date-retrieval diagnostic measured how well cosine similarity ranked recordings from the same date among clips from other callers, first averaging within query date.

On the same 125 test clips from 2020, the fixed Perch head gave 39.2\% macro-F1 when trained on 176 clips from 2018 and 47.0\% with all 376 pre-2020 clips. Across 50 pre-2020 sub-samples retaining the same training caller roster and number of training dates as 2018, training size ranged from 168 to 184 clips and median macro-F1 was 34.6\% (range, 24.9 to 43.8). Each draw included at least one 2019 date and retained whole dates. The sub-samples also alter the training-date and caller-frequency distributions.

The caller-date permutation test averaged the frozen Perch embeddings within caller-date and kept dates shared by multiple callers. Under the null, caller labels were permuted among the whole caller-date cells within each date. Thus the labels present on a date and the unit of replication were retained. We refit the fixed classifier and recomputed pooled macro-F1 on the original date folds for each of 999 draws. This test assumes exchangeability of caller-date cells within a day under the null. The comparator estimates recognition above a null that preserves date membership and cannot rule out recurring caller-associated contexts.

\begin{figure}[!htb]
\centering
\includegraphics[width=\linewidth]{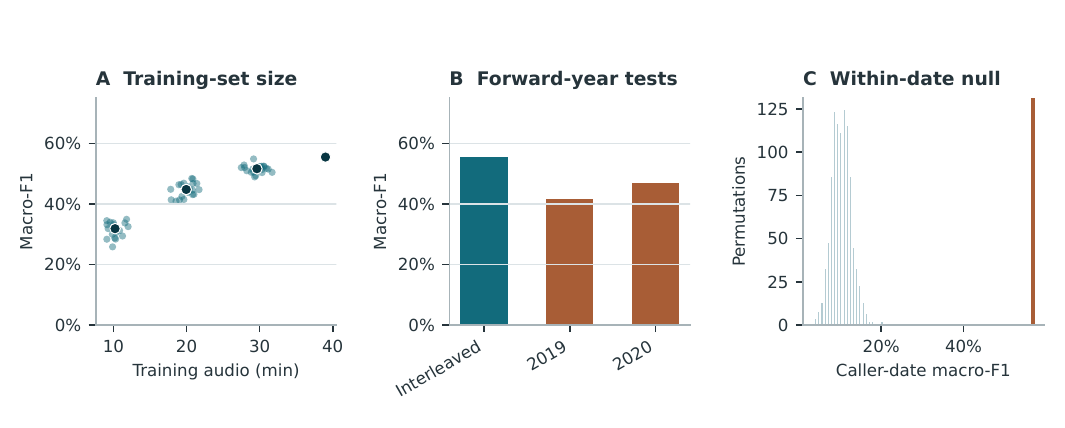}
\caption{\textbf{Grouped recognition controls.} (A) Fixed Perch head, with fractional samples drawn by date from the training portion of each original fold, conditional on retaining all caller classes. Larger dots are medians. (B) In the interleaved date folds, each recording date was held out as a unit, and training dates could fall before or after a test date. In the forward-year tests, all training dates preceded the test year. Training counts and test-date composition differed between these evaluations. (C) The fixed Perch test on caller-date cells observed on shared dates. The vertical line gives the observed macro-F1 over cells. The histogram shows label permutations within each recording date.}
\label{fig:recognition-controls}
\end{figure}

Figure~\ref{fig:recognition-controls} shows the training-size, forward-year and within-date permutation results.

\FloatBarrier
\section{Model configuration and waveform controls}
\label{app:models-waveforms}

\subsection{Embedding fusion and acoustic window length}
\label{app:fusion}

A broader search was conducted for the Perch pipeline. It used the whole-call and short-window Perch cosine similarities, their mean and a fusion of that mean with ECAPA-TDNN cosine similarity. The four similarity representations, four kernel settings, four $C$ values and two weighting schemes gave 128 configurations compared by macro-F1 in the inner folds. The broader search yielded 64.0\% macro-F1, a paired difference of 2.3 points (95\% date-bootstrap interval, $-2.2$ to $+7.1$) from the original whole-clip Perch pipeline. Both searches use the 501 clips in the analysis cohort and the original date-fold assignments.

The broader nested pipeline correctly classified 343 of 501 held-out clips (68.5\% accuracy, 64.0\% macro-F1). The correct caller appeared among the three highest-ranked candidates for 89.0\% of clips. Fusion was selected in two outer folds, the mean of whole-call and short-window Perch similarities in two, and short-window Perch in one. With a fixed class-weighted RBF SVM, macro-F1 was 55.6\% for whole-call Perch and 57.2\% for the 2.5-s-window variant. Both settings pooled information across the clip.

\subsection{AVES layer selection and the CNN trained from scratch}
\label{app:aves-cnn}

We mean-pooled features across frames from each of the 12 AVES-bio transformer blocks. We selected the layer and 24-setting SVM configuration jointly using three inner folds grouped by recording date, with 288 layer--head combinations. Blocks 9, 10, 10, 10 and 6 were selected in the five outer folds. The randomly initialized CNN sanity check used 64 log-mel bands from 80 to 7,600~Hz, a 25-ms window and a 10-ms hop at 16~kHz. We created 2.5-s windows with evenly spaced starts and reflected short clips at their ends. The network used three convolutional, batch-normalization and pooling stages (16, 32 and 64 channels), global mean pooling, 0.20 dropout and a linear classifier. Each epoch sampled one window per training clip. We used training-fold normalization, inverse-frequency loss weights, AdamW with learning rate and weight decay both $10^{-3}$, and batches of up to 32 clips. We chose 8, 16 or 24 epochs by pooled macro-F1 across three training-date folds and averaged window logits for each held-out clip. The sanity check achieved 13.1\% macro-F1 (9.8 to 16.2) on all 501 clips. The layer-selected AVES pipeline gave 40.5\%, compared with 38.8\% for the final layer ($+1.7$ points, $-2.5$ to $+5.7$).

\subsection{Clip duration, editing and bandwidth}
\label{app:editing-bandwidth}

The duration-only input was log clip duration. Edge trimming removed 10\% at each end before Perch windowing. The fixed-length comparison was restricted to the same 443 clips, each at least 2.5~s. The center 2.5~s was either padded symmetrically with zeros to five seconds or repeated twice. Each waveform condition had its own SVM trained on the outer training dates. Perch bandwidth was limited by poly-phase resampling from 32 to 16~kHz and back to the required 32~kHz input. We tested fixed and nested heads for the bandwidth analysis. The latter used a 24-setting grid independently for each input condition. Trimming changed fixed Perch macro-F1 by $-0.7$ points (95\% paired date-bootstrap interval, $-3.3$ to $+1.8$). On the 443 clips eligible for the constant-length comparison, fixed whole-clip Perch yielded 56.0\% macro-F1. Restricting the input to the central 2.5~s yielded 50.2\% with zero padding and 49.3\% with repetition.

\subsection{Recognition in time excerpts and frequency bands}
\label{app:waveform-results}

\subsubsection{Excerpt selection and frequency-band manipulation}
\label{app:waveform-methods}

We used the original five date folds for all classifier comparisons within each matched analysis. For clips at least three seconds long, we extracted fixed one-second excerpts at the beginning, midpoint and end. We also selected the highest-energy one-second excerpt in the 250--7000~Hz band from candidates 100~ms apart, including the final possible onset, and selected the lowest-energy non-overlapping excerpt. For a secondary comparison we selected non-overlapping windows dominated by tracked pitch in 200--500 or 800--2000~Hz. Each window needed at least 20 frames in its range and at least 70\% of its periodic frames in that range. We retained callers with such pairs in at least three folds.

We isolated or omitted five octave bands from 250 to 8000~Hz by applying frequency weights with raised-cosine transitions spanning $\pm10\%$ of each band edge and reconstructing the audio. The omitted version used the complementary weights. We matched each transformed input to $-30$~dBFS root-mean-square level before Perch padding. We trained the same class-balanced RBF SVM on embeddings of each waveform condition and evaluated on that condition in held-out dates. In an additional test, the scaler and SVM were fitted to intact training clips and evaluated on intact and band-removed clips from the same held-out dates. Paired intervals resampled recording dates using the same fitted predictions and test clips for all conditions within an analysis.

\subsubsection{Recognition after restricting time or frequency}

On all 501 eligible clips, the level-matched whole-call Perch classifier reached 55.7\% macro-F1. The isolated 250--500~Hz and 1000--2000~Hz bands reached 42.9\% and 48.5\%, respectively. Removing the 250--500~Hz band only at inference reduced the fixed-head macro-F1 from 55.7\% to 50.2\%, a change of $-5.5$ points (95\% paired date-bootstrap interval, $-8.6$ to $-2.5$). Refitting within the band-removed condition yielded 55.5\% ($-0.3$ points relative to the intact baseline, $-3.2$ to $+2.8$). Both tests matched root-mean-square level before Perch encoding. The inference-only manipulation also changes the model input distribution.

Across 421 clips from 11 callers with sufficient duration, the loudest one-second excerpt yielded 47.6\% macro-F1 and the disjoint quiet excerpt yielded 17.8\% (paired difference, 29.8 points, 23.1 to 35.7). In 124 clips from eight callers with matched low- and high-pitch excerpts across folds, removing 250--500~Hz cost 7.5 points (1.8 to 13.9) for low-pitch excerpts and $-4.2$ points ($-10.2$ to 0.6) for high-pitch excerpts. The relative loss was 11.7 points greater for low-pitch excerpts (4.5 to 19.6).

\subsubsection{Periodic sound in quiet excerpts}
\label{app:quiet-audit}

In the original one-second excerpts, we measured broadband root-mean-square level before gain normalization. We then used Praat raw autocorrelation (70--2000~Hz, 10-ms frame spacing) to flag periodic runs with strength of at least 0.65. At least ten consecutive accepted frames occurred in 252 of the 421 quiet excerpts and 370 of the 421 loud excerpts. The median loud-minus-quiet level was 14.9~dB (middle 50\%, 9.8 to 20.8). These are acoustic proxies. A periodic run does not identify a source, and the level difference does not establish a signal-to-noise ratio.

\FloatBarrier
\section{Acoustic differences between callers}
\label{app:acoustic-differences}

\subsection{Pitch, spectral shape and envelope timing}
\label{app:cue-family-methods}

We downmixed clips to mono and resampled them to 16~kHz for acoustic analysis. Spectral summaries used 25-ms Hann windows at 10-ms steps. Within each clip we selected the loudest quarter of frames by energy in 250--7000~Hz and measured spectral centroid, spread, entropy, and relative power in the 250--500, 500--1000, 1000--2000, 2000--4000 and 4000--7000~Hz bands. Sensitivity analyses included the same features from the quietest quarter as covariates and recalculated loud-frame features above 500~Hz. Quiet frames served as a proxy for lower-level recording content and could include parts of the call.

We estimated pitch with the raw autocorrelation method in Praat~\cite{boersma2001} using version~0.4.7 of the Parselmouth Python interface~\cite{jadoul2018parselmouth}. We used a 10-ms step, a 70--2000~Hz range, and a minimum periodicity strength of 0.55. We summarized median pitch, the 10th--90th percentile range, the upper percentile relative to the median, and the median absolute step between consecutive accepted frames, in semitones. Comparisons including pitch required at least ten qualifying frames above the median band level per clip and a defined step measurement. Timing summaries described the smoothed band-energy envelope using peak rate, fraction of time within 15~dB of the maximum, relative energy center, and the log ratio of modulation power at 1--3 versus 3--8~Hz. We included clip duration and root-mean-square level as recording and editing controls.

\subsection{Contribution of each cue family to caller classification}
\label{app:cue-family-results}

In the supplementary feature-family ablation we used the existing five date folds with a fixed class-balanced logistic regression ($C=1$) and fitted feature standardization on each training fold. We evaluated each family alone, the full model with the control variables, and models omitting one family at a time. We recomputed pooled macro-F1 from 5,000 paired bootstrap resamples of recording dates, conditional on the fitted predictions. For descriptive caller effects we averaged each feature within caller-date, retained dates shared by multiple callers, and calculated the reduction in residual sum of squares when adding caller to a date fixed-effects model, relative to the date-only residual sum of squares.

The pitch-matched analyses used the same 499 clips from 11 callers on 85 recording dates for every feature family. Spectral shape alone yielded 24.0\% macro-F1, compared with 14.2\% for pitch and 11.8\% for envelope timing. Combining all three families with clip duration and level gave 30.4\%, compared with 8.1\% for duration and level alone. Removing spectral shape reduced macro-F1 by 8.4 percentage points (95\% paired date-bootstrap interval, 4.9 to 11.5). The corresponding reductions for pitch and timing were 4.0 (0.5 to 7.6) and 1.4 ($-1.5$ to 4.5) points.

Spectral shape added 3.4 points (0.1 to 6.7) when quiet-frame spectral features were included as covariates in the pitch-matched analysis. Recalculating loud-frame spectra above 500~Hz yielded additions of 0.4 points ($-3.1$ to 3.9) in the pitch-matched analysis and 4.6 points (0.9 to 8.5) in the 501-clip analysis without pitch features.

\subsection{Repeatability of acoustic differences across dates}
\label{app:repeatability}

\subsubsection{Measurements, adjustment and held-out comparisons}
\label{app:repeatability-methods}

We tested 29 measurements directly, independent of the recognition classifier. In addition to the whole-clip features above, we measured the median and inter-quartile range of gaps between acoustic envelope peaks and the relative length of early and late gaps. Peaks were detected in the smoothed 150--7000~Hz energy envelope with at least 6~dB prominence and 100~ms separation. Peaks more than 24~dB below the envelope maximum were excluded. We calculated positional spectra in the louder half of frames in fixed one-second excerpts from the beginning, center and end of clips at least three seconds long.

For the conditional spectra we used 40-ms Hann windows at 10-ms steps. Frames above median band level with Praat autocorrelation strength of at least 0.65 were grouped by tracked fundamental frequency. In the 270--470~Hz group, we separated 250--500~Hz energy within 35~Hz of the tracked fundamental from the remaining energy in that band. We also measured low-band energy in the 600--1800~Hz group. Each conditional summary required at least 15 qualifying frames in the relevant group.

For each measurement we took one median per caller-date and kept dates shared by multiple callers with eligible recordings. Callers required observations in at least three folds, with at least three callers and 12 shared dates per test. In the reduced analysis, we accounted for date fixed effects, clip duration, overall level and quiet-frame centroid and relative 250--500~Hz energy. We used the reduction in residual sum of squares when adding caller as partial $R^2$. We estimated permutation probabilities by shuffling reduced-model residuals within dates in 4,999 Freedman--Lane draws \cite{freedman1983}, with Holm adjustment over the 29 measurements. The permutation reference assumes residual exchangeability within dates. For repeatability we estimated caller offsets and nuisance slopes on training dates only, then compared the estimated ordering of same-date caller pairs with their observed adjusted differences on the held-out date. We averaged within date and weighted dates equally. The 95\% intervals used 5,000 resampled dates, conditional on the fitted comparisons. The middle-versus-edge contrast resampled identical dates across excerpt positions.

For the caller-date plots, we used nuisance slopes from the full model to adjust each caller-date median and then centered values within date. The accompanying pairwise plots use nuisance slopes and expected caller differences estimated on training dates only. For spectrogram examples, we considered 3--10-s clips with measurable median peak spacing. We selected the pair of males with the most shared eligible dates and the dates nearest the first and third chronological quartiles within that pair. For each caller-date we plotted the clip nearest the median eligible duration, breaking ties by recording metadata.

\subsubsection{Caller differences and held-out ordering agreement}
\label{app:repeatability-results}

\begin{figure}[!htb]
\centering
\includegraphics[width=\linewidth]{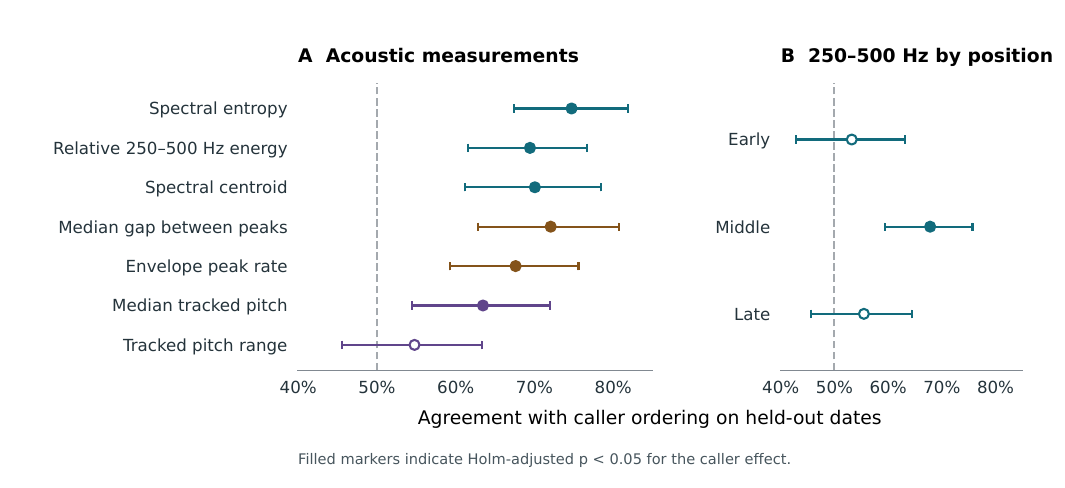}
\caption{\textbf{Repeatability of acoustic differences on held-out recording dates.} (A) Selected spectral, timing and pitch measurements. (B) Relative 250--500~Hz energy in fixed one-second excerpts compared on the same 59 shared dates. Agreement measures whether the direction of a caller-pair difference estimated from other dates matched the adjusted difference on the held-out date. Dates were weighted equally, and bars show 95\% date-bootstrap intervals conditional on the fitted comparisons. Reference-detector peak-spacing agreement was 72.1\% on the 55 eligible dates shown and 61.6\% on the 45 dates eligible under all detector settings. The dashed line marks 50\% agreement.}
\label{fig:acoustic-ordering}
\end{figure}

\begin{figure}[!htb]
\centering
\includegraphics[width=\linewidth]{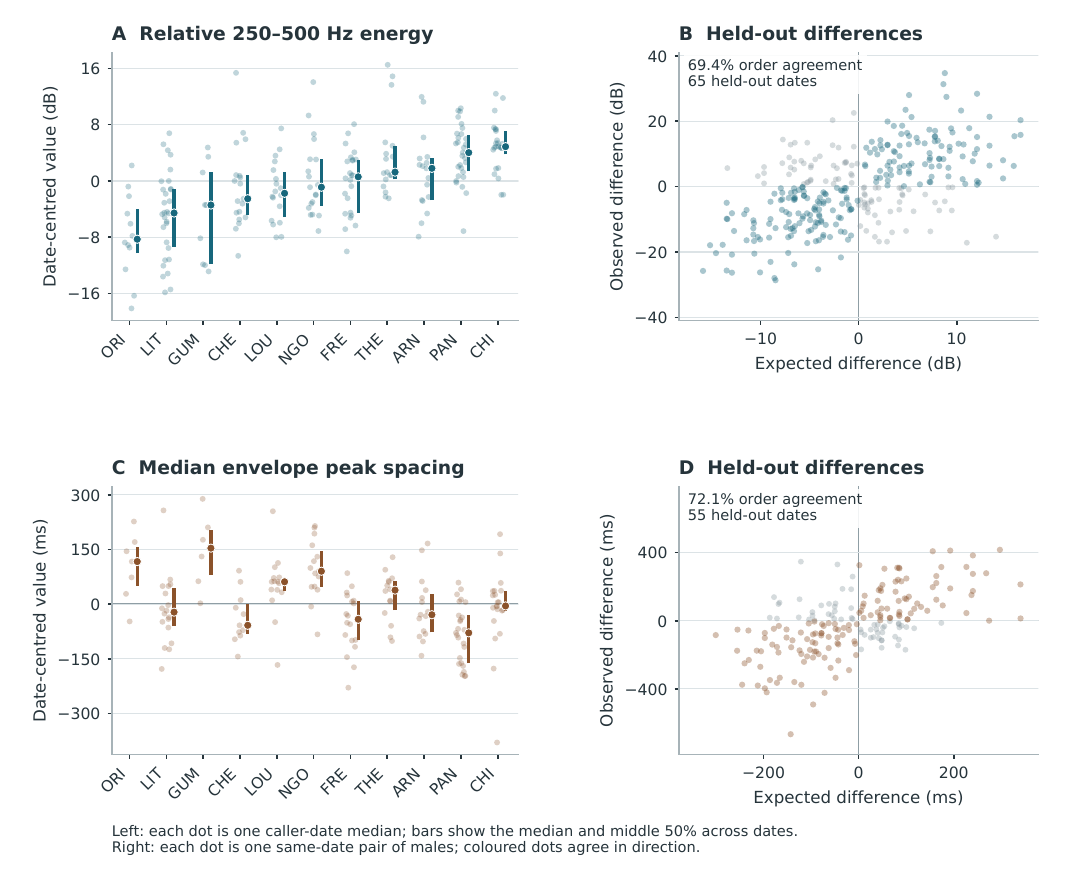}
\caption{\textbf{Individual differences and their recurrence on held-out dates.} (A,C) Each small dot represents one caller-date median after adjustment for clip duration, overall level and the quiet-frame spectral measurements. Values are centered within each date. Large points mark each male's median and bars span the middle 50\% of his dates. (B,D) Each dot is one pair of males on one shared held-out date. The horizontal axis shows the expected difference estimated from other dates. The vertical axis shows the adjusted observed difference on the held-out date. Colored points agree in direction. The percentages weight each date equally. Several pairs can share the same date. With the reference peak detector, spacing agreement was 72.1\% on the 55 eligible dates shown and 61.6\% on the 45 dates eligible under all detector settings.}
\label{fig:caller-date-evidence}
\end{figure}

We tested 29 acoustic measurements after adjusting for recording date, clip duration, overall level, and the spectral centroid and relative 250--500~Hz energy of quiet frames. Holm adjustment applies to the caller-effect tests. The reported held-out agreement intervals are descriptive for selected features. The caller effect survived Holm correction for several spectral measures, median tracked pitch and temporal properties including envelope peak rate and median inter-peak spacing (Figure~\ref{fig:acoustic-ordering}A). For relative 250--500~Hz energy, the caller effect explained 36.1\% of the residual variation among caller-date medians (partial $R^2=0.361$) across 65 shared dates. For median spacing between envelope peaks, it explained 42.9\% across 55 eligible shared dates. The permutation-null medians were 0.065 and 0.094 on the partial $R^2$ scale, and the 95th percentiles were 0.121 and 0.177. Figure~\ref{fig:caller-date-evidence}A,C shows the adjusted caller-date measurements for these two cues.

On held-out dates, the expected direction of between-caller differences agreed with the adjusted observations on 69.4\% of comparisons for relative 250--500~Hz energy (95\% date-bootstrap interval, 61.6 to 76.7), 74.7\% for spectral entropy (67.4 to 81.8), 72.1\% for median inter-peak spacing (62.8 to 80.7), and 63.5\% for median tracked pitch (54.4 to 72.0). Pitch range and variation in peak spacing showed weaker evidence of repeatable differences. Figure~\ref{fig:caller-date-evidence}B,D compares expected and observed differences for pairs of males.

On 59 shared dates, ordering agreement for relative 250--500~Hz energy was 67.8\% in the middle one-second excerpt and 53.2\% and 55.5\% in the early and late excerpts, respectively. The middle exceeded the mean of the edge excerpts by 13.5 percentage points (paired interval, 3.4 to 22.9, Figure~\ref{fig:acoustic-ordering}B). These positions refer to the retained clip. The two-feature analysis of relative low-band energy and spectral entropy, on eligible caller pairs, gave a middle-minus-edge difference of 3.8 points ($-6.6$ to 14.2). The analyses differ in features, eligibility and prediction rule. Both use retained-clip positions. Pitch-conditioned spectral measurements within and outside the tracked fundamental showed weaker repeatability and left the source of the low-band difference unresolved.

\begin{figure}[!htb]
\centering
\includegraphics[width=0.90\linewidth]{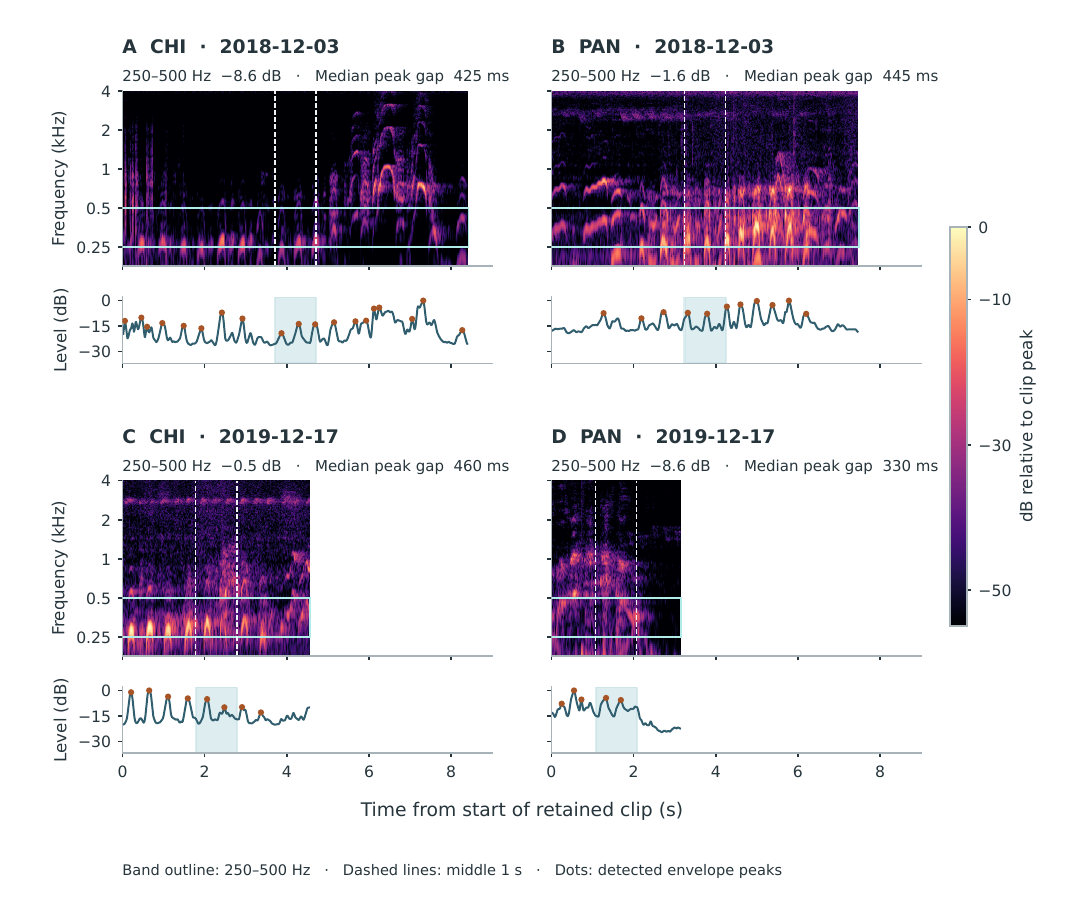}
\caption{\textbf{Spectral energy and envelope timing in matched-date pant-hoot recordings.} Columns show males CHI and PAN and rows show two shared dates. Each panel displays a 40-ms spectrogram above the smoothed energy envelope of the retained clip. Spectrogram colors and envelope levels are relative to their respective maxima within the clip. The outline marks 250--500~Hz and dashed lines mark the middle one second, also shaded below. Dots identify envelope peaks meeting the automated detection rule. The panel labels give the unadjusted per-clip relative 250--500~Hz energy and median inter-peak spacing. The energy measurement expresses the fraction of 250--7000~Hz power in the 250--500~Hz band, in decibels, using the loudest quarter of analysis frames. These unadjusted examples illustrate how both measurements are obtained. The ordering of the two males reverses across dates for both measurements. The aggregate repeatability estimates use adjusted caller-date medians.}
\label{fig:matched-call-spectrograms}
\end{figure}

Figure~\ref{fig:matched-call-spectrograms} illustrates the measurements and how the ordering can reverse across dates.

\subsection{Sensitivity to measurement and adjustment choices}
\label{app:measurement-sensitivity}

For estimator sensitivity we repeated ordering comparisons on common eligible clips within each cue family. We varied the spectral band (250--450, 250--500 or 300--600~Hz) and tested removing 10\% at either clip edge. The timing analysis also varied envelope-peak prominence (4, 6 or 8~dB) and peak separation (80, 100 or 120~ms), retaining intervals of 100--1500~ms for the spacing summary. We removed each caller in turn and refit the ordering analysis on the other callers. For a pitch-tracker sensitivity check we compared Praat raw autocorrelation and raw cross-correlation on accepted loud frames, with matching scoring settings and a common frame grid. These are estimator and cohort sensitivity analyses.

For the same eligible clips, changing the low-band edges or removing 10\% at each clip boundary gave 69.4\% to 71.7\% held-out ordering agreement across settings. In the leave-one-male-out analysis, agreement ranged from 64.4\% to 76.3\% for relative 250--500~Hz energy and from 65.9\% to 75.6\% for median peak spacing. On the common subset with an estimate under every timing setting (45 shared dates), the reference peak detector gave 61.6\% agreement, compared with 72.6\% at 4~dB prominence and 57.3\% at 8~dB. The latter interval included 50\%.

Praat autocorrelation and cross-correlation estimates were within one semitone on 94.2\% of the 91,205 frames accepted by both trackers, and differed by approximately an octave on 1.5\% of those frames. Median tracked pitch showed similar held-out ordering across the two estimators. Agreement between algorithms measures consistency and leaves absolute pitch accuracy unverified. 

On the same 317 pair comparisons across 65 dates, relative 250--500~Hz energy agreement was 74.0\% with date grouping alone, 69.2\% with duration and overall level, 67.6\% with these covariates and quiet-frame centroid, and 69.4\% when quiet-frame low-band energy was also included.

\subsection{Pairwise cue differences and acoustic dimensionality}
\label{app:pairwise-cues}

\subsubsection{Matched-date comparisons and low-rank acoustic profiles}

We tested three spectral summaries (relative 250--500~Hz energy, spectral entropy and spectral centroid), two pitch summaries (median and range) and three timing summaries (median and inter-quartile range of inter-peak spacing, and peak rate). Every comparison across cue families used the same complete clips. We took the median of each feature within caller-date. We retained dates with at least two eligible callers. All 55 pairs were tabulated. The displayed cue comparisons used pairs with at least five complete shared dates in at least three of the original date folds. A sensitivity analysis retained peak rate as the sole timing measure. A separate position analysis used relative 250--500~Hz energy and spectral entropy on one-second excerpts at the beginning, center and end.

Within each outer training set, we fitted the nuisance terms and caller offsets from date-centered observations. We then scaled adjusted features by their training standard deviation across date-centered caller-date observations. For each pair, the expected difference was the mean adjusted difference on its shared training dates. We estimated a pooled Ledoit--Wolf shrinkage covariance from the training residuals, adding 0.05 to the diagonal in the standardized feature space. The regularized linear discriminant assigned the two held-out caller-date observations to the two known identities by scoring their adjusted difference with the inverse-covariance-weighted expected difference. A score of zero received half credit. We fit models with each family, each combination of two families and all three. For nested comparisons, we used other date folds to choose a single family either for each pair or globally, using date-weighted agreement for global choice. Pair-specific selection required at least three valid inner dates in at least two folds. We compared models on the same evaluable outer dates and bootstrapped entire dates to retain the dependencies between pairs.

For the dimensionality analysis we estimated standardized caller profiles on the outer training dates, centered features across males, gave the three families equal aggregate weight and truncated the singular value decomposition to each candidate rank. Rank zero predicts zero difference. We averaged squared prediction errors first over pairs within each held-out date and then over dates. Paired date resampling quantified uncertainty in error differences across ranks.

\subsubsection{Cue selection and dimensionality on held-out dates}

\begin{figure}[!htb]
\centering
\includegraphics[width=0.93\linewidth]{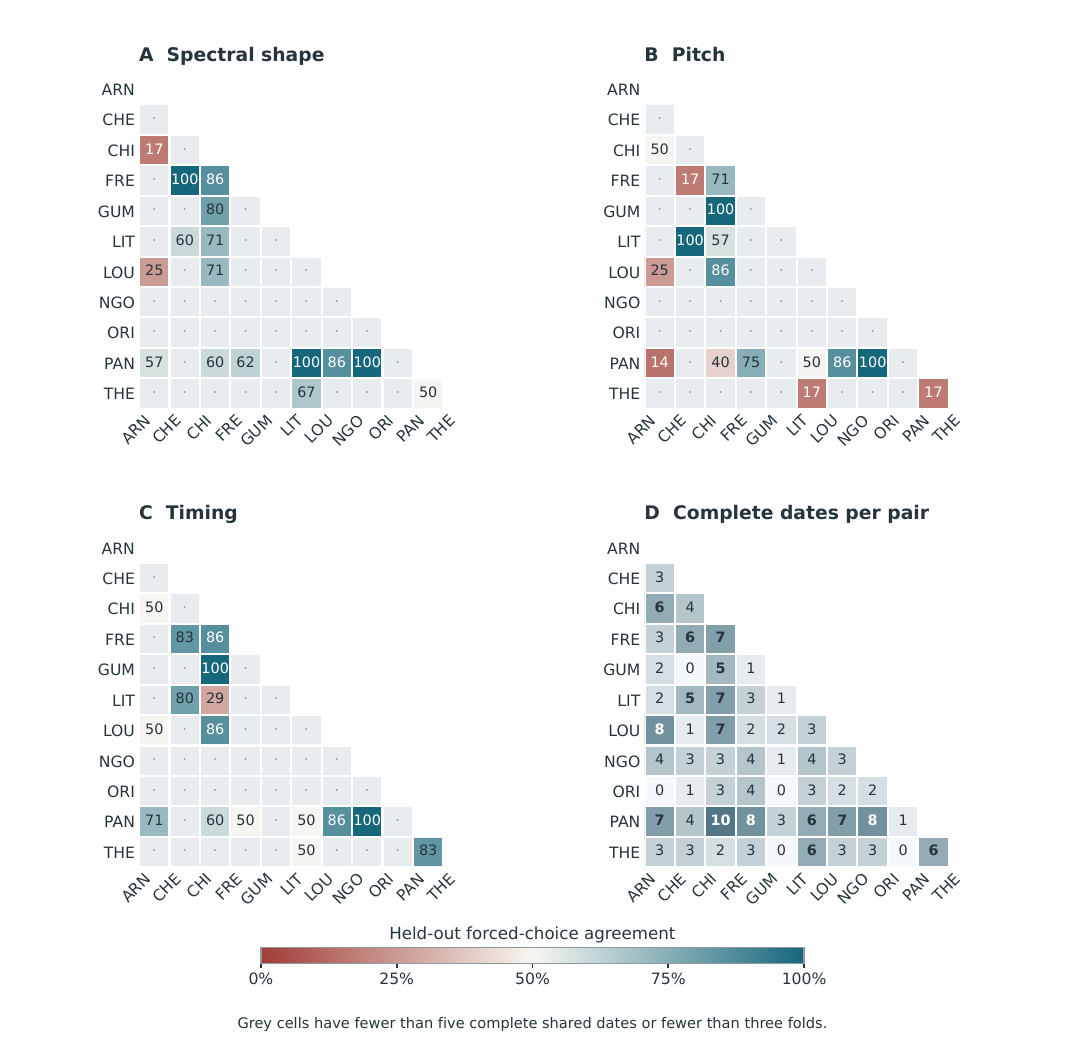}
\caption{\textbf{Held-out acoustic agreement across pairs of males.} (A--C) Cells give the percentage of shared held-out recording dates on which a feature family assigned the two matched observations to the two identities in the correct order. Chance agreement is 50\%. Gray cells flag limited support. (D) Counts include every pair and show complete shared recording dates, with bold counts for the 16 pairs shown in A--C. Individual scores are exploratory and their precision varies with date coverage.}
\label{fig:acoustic-pairs}
\end{figure}

Complete observations of the eight selected features were available for 352 clips in 165 caller-date cells on 55 shared dates. Sixteen of the 55 possible male pairs had at least five complete shared dates spanning at least three folds (Figure~\ref{fig:acoustic-pairs}D). On those pairs, spectral, pitch and temporal features yielded 70.0\%, 56.8\% and 68.2\% date-weighted forced-choice agreement, respectively. Cue rankings varied by pair (Figure~\ref{fig:acoustic-pairs}A--C). Individual pair scores are based on few independent dates.

Nested comparisons used 93 observations from 15 pairs on 43 dates. Choosing a family per pair gave 69.5\% agreement and using one family across pairs gave 68.7\%, a 0.8-point difference (95\% paired date-bootstrap interval, $-4.7$ to 7.4). Combining all families gave 63.9\%, a change of $-5.6$ points compared with pair-specific family selection ($-17.5$ to 5.7). Using peak rate as the sole timing measure increased coverage to 28 pairs. In that analysis the combined families gave a 4.0-point difference relative to pair-specific family selection ($-5.7$ to 13.9), and pair-specific relative to global selection gave a $-4.8$-point difference ($-11.9$ to 1.5).

\begin{figure}[!htbp]
\centering
\includegraphics[width=\linewidth]{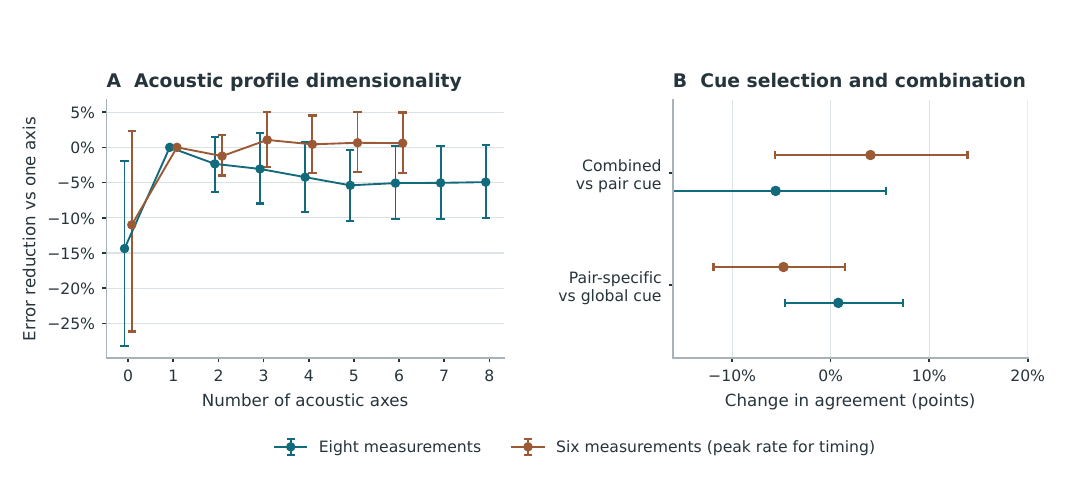}
\caption{\textbf{Predictive dimensionality and cue complementarity.} (A) Date-held-out error reduction relative to a single-axis acoustic profile. Positive values indicate lower prediction error. (B) Differences in held-out forced-choice agreement for combining families versus selecting one per pair, and for pair-specific versus global family selection. Bars show paired 95\% date-bootstrap intervals. The six-measurement sensitivity analysis uses peak rate as the only timing variable, increasing matched-date coverage.}
\label{fig:acoustic-pair-ranks}
\end{figure}

For direct prediction of adjusted acoustic differences, the held-out mean squared error was 3.214 with zero caller axes, 2.810 with one and 2.876 with two (Figure~\ref{fig:acoustic-pair-ranks}A). Relative to one axis, two axes changed the error by $+2.3\%$ (95\% interval, $-1.5\%$ to $+6.4\%$). Restricting the timing family to peak rate yielded a $+1.2\%$ difference ($-1.8\%$ to $+4.0\%$). Both intervals included zero. At fixed excerpt positions, the two spectral measurements yielded 50.4\%, 56.7\% and 55.4\% date-weighted agreement in early, middle and late excerpts over 24 eligible pairs. The middle exceeded the average of the edges by 3.8 points ($-6.6$ to 14.2). Excerpts were defined by their position in the retained clip.

\FloatBarrier
\end{document}